\documentclass[conference]{IEEEtran}

\usepackage{cite}
\usepackage{amsmath,amssymb}
\usepackage{graphicx}
\usepackage{textcomp}
\usepackage{xcolor}
\usepackage{booktabs}
\usepackage{tikz}
\usetikzlibrary{arrows.meta,positioning}
\usepackage{pgfplots}
\pgfplotsset{compat=1.16}

\begin{document}

\title{Confound-Aware Phishing-Domain Detection on\\
Certificate-Transparency Streams}

\author{\IEEEauthorblockN{Naveen Karthikeyan, Pranav Swaroop S, R. Suhaas, and Gokulakrishnan S.}
\IEEEauthorblockA{\textit{Department of Computer Science and Engineering} \\
\textit{PES University}, Bengaluru, India \\
naveenkar25@gmail.com, pranavswaroop1234567890@gmail.com, \\
suhaasravindra@gmail.com, gokulakrishnan.s@pes.edu}
\thanks{\emph{Preliminary results.} The evaluation pool is mid-accumulation; a
definitive run at the target positive count is future work.}}

\maketitle

\begin{abstract}
Certificate Transparency (CT) logs record every publicly trusted TLS certificate
at issuance, exposing phishing infrastructure before reactive blocklists
converge~\cite{bell,phishtime}. Exploiting this surface requires classifiers whose
measured accuracy reflects phishing signal rather than corpus assembly, yet standard
corpora pair URL-derived phishing feeds with bare benign top-lists, letting string
length, entropy, and top-level-domain (TLD) mix separate the classes before any
semantics are involved. We present a confound-aware pipeline for the CT stream: a
measure-and-remove protocol that quantifies corpus confounds with
information-theoretic gauges and removes them by graduated matching, a
character-level lexical model evaluated under it, and a five-signal multimodal stack.
Matching shows that, on our corpora and likely on similarly assembled ones, roughly
two thirds of naive string-only accuracy is corpus construction. Fusing
infrastructure evidence raises within-TLD macro-AUC from 0.569 to 0.701 (five-seed
mean), but a confound audit attributes about 70\% of this gain to one feature,
registration age: age-matching shrinks the within-TLD step-up to $+0.088$, and
removing age leaves only the smaller certificate-profile contribution. A live
8.6-hour run over 32{,}902 fresh registrables surfaces coordinated abuse not listed
by public feeds at scoring time, though lead time over blocklists is not yet
measured. Results are preliminary, with bootstrap CIs and five-seed variance.
\end{abstract}


\section{Introduction}

Among initial-access techniques observed in network intrusions, phishing remains
one of the most common, and machine learning for phishing-domain identification has
grown into a large literature with strong reported results: models that score a URL
or domain string routinely publish ROC-AUC above 0.95~\cite{urlnet,urltran,sahoo}.
Taken at face value, these numbers suggest the string-classification problem is
nearly closed.

Building a working detector on live Certificate Transparency (CT) telemetry led us
to examine that conclusion from the deployment side. The question this paper
answers is a measurement question: of the accuracy a phishing-domain classifier
reports, what fraction is attributable to the phishing itself, and what fraction to
the way its training and evaluation corpus was assembled?

The mechanism behind the concern is simple to state. Feeds that supply phishing
labels distribute full hostnames derived from reported URLs, whereas the benign side
of most corpora comes from popularity rankings such as Tranco~\cite{tranco}, which
list bare registrable domains. Before any label semantics enter the picture, the two
sources already differ: phishing rows arrive longer, higher-entropy, and
concentrated in inexpensive top-level domains (TLDs). A classifier---or even one
hand-picked feature---can therefore separate source from source while appearing to
separate class from class. Pitfalls of this family are well documented in security
ML~\cite{arp,tesseract,sommer}, but they are seldom controlled in the
phishing-domain setting.

We make confound control the object of study rather than a preprocessing detail,
and we do so on a live network surface: the public CT log stream, which surfaces
attacker infrastructure at certificate issuance, hours before reactive blocklists
converge~\cite{bell,phishtime}. Our contributions:
\begin{itemize}
\item \textbf{A measure-and-remove protocol for corpus confounds}
(Sec.~\ref{sec:data}). Two gauges---the mutual information $I(\text{label};\text{TLD})$
and single-feature AUC rulers---quantify each confound, and a graduated corpus
series removes them one at a time. On the naive corpus a lone length feature reaches
AUC 0.831, within 0.02 of a trained gradient-boosted model; after matching, about
two thirds of the apparent signal is gone (Sec.~\ref{sec:vi-a}).
\item \textbf{An architecture-parity result} (Sec.~\ref{sec:vi-b}). With honest data,
a 675k-parameter character CNN and a character transformer are statistically
indistinguishable, so gains claimed from architecture on confounded corpora deserve
scrutiny.
\item \textbf{A where-the-signal-lives result, audited for confounds}
(Sec.~\ref{sec:vi-c}). Fusing infrastructure evidence raises within-TLD macro-AUC
from 0.569 to 0.701 (five-seed mean), but about 70\% of that 0.132 gain (0.091 AUC)
is registration age: the step-up shrinks to $+0.088$ once the evaluation set is
age-matched, and removing the age feature leaves a within-TLD residual of $+0.041$
(0.610 vs.\ the certificate-profile-only 0.608). That residual is the
certificate-profile head, whose within-TLD step-up ($+0.048$) is significant;
registrar/country risk, ASN reputation, and IP count each contribute at most 0.009.
\item \textbf{A live-deployment account} (Sec.~\ref{sec:live}). An 8.6-hour
continuous run over 32,902 unique registrables, reported with automated oracles and
objective campaign-structure analysis rather than a manually tuned precision figure.
\item \textbf{A reproducibility posture.} Bootstrap confidence intervals, five-seed
variance, SHA-256-frozen corpora, and a post-audit regeneration under eight
correctness fixes that shifted every headline by less than 0.005 AUC
(Sec.~\ref{sec:vi-e}).
\end{itemize}
The thesis has two halves. First, on our corpora---and, we argue, on similarly
assembled ones---most of the apparent string-only accuracy is corpus construction;
with confounds held constant, string-only separation drops to within-TLD AUC near
0.57. Second, the detection capacity that survives lives mainly in registration age
(about 70\% of the fused gain), with a smaller but significant certificate-profile
contribution, rather than in the characters of the domain---and the age signal is
itself partly an artifact of how benign domains are sampled.

\begin{table}[!t]
\caption{Positioning against the closest prior systems. This work is not the first
to mine CT logs or to use infrastructure evidence; it is, to our knowledge, the first
to measure and remove corpus confounds in this setting and to report a
confound-controlled live deployment.}
\label{tab:pos}
\centering
\resizebox{\columnwidth}{!}{%
\begin{tabular}{@{}lllcc@{}}
\toprule
System & Signal surface & Infra. & Confound & Live \\
 & & evid. & ctrl. & run \\
\midrule
URLNet~\cite{urlnet}, URLTran~\cite{urltran} & URL string & -- & -- & -- \\
PREDATOR~\cite{predator} & registration & \checkmark & -- & \checkmark \\
EXPOSURE~\cite{exposure} & passive DNS & \checkmark & -- & \checkmark \\
Phish-Hook~\cite{phishhook} & CT issuance & -- & -- & -- \\
Drichel et al.~\cite{drichel} & CT issuance & partial & -- & -- \\
\textbf{This work} & CT issuance & \checkmark & \checkmark & \checkmark \\
\bottomrule
\end{tabular}}
\end{table}

\section{Related Work}

\subsubsection{Mining CT logs for phishing}
Detectors have previously been attached directly to the certificate stream.
Phish-Hook~\cite{phishhook} scores certificates incrementally as they are logged, and
Drichel et al.~\cite{drichel} build a classification pipeline evaluated on CT-log
data. Both classify at issuance time, as we do; neither examines the source-format
and TLD confounds that this paper measures and removes. Measurement studies of the
CT ecosystem itself~\cite{scheitle,vandersloot} establish the coverage and latency
properties that make the stream a viable early-warning surface~\cite{rfc6962}.

\subsubsection{String-based detection}
Scoring a URL or domain from its characters has a long lineage, from hand-crafted
lexical classifiers~\cite{garera,blum} and content-assisted approaches~\cite{cantina}
to character-level CNNs in the URLNet family~\cite{urlnet} and URL transformers such
as URLTran~\cite{urltran}. Two design choices in that literature matter here.
Character-level tokenization preserves the single-character substitutions
(\texttt{paypa1}) that subword vocabularies fragment away, so we adopt it for our
lexical models. More consequentially, these systems are evaluated on corpora that
pair full-URL phishing feeds with bare-registrable benign lists. We did not
re-evaluate URLNet or URLTran; rather, our confound measurements on comparably
assembled corpora indicate that a substantial fraction of the headline numbers
reported in this setting reflects that pairing rather than phishing signal. A
complementary body of work scores domains from registration and hosting evidence
instead---PREDATOR~\cite{predator} at registration time, EXPOSURE~\cite{exposure}
from passive DNS---and our multimodal stack (Sec.~\ref{sec:vi-c}) brings that
evidence to certificate-issuance time and fuses it with the confound-controlled
string score.

\subsubsection{Evaluation methodology in security ML}
Sommer and Paxson~\cite{sommer} catalogued why ML transfers poorly to operational
network defense; TESSERACT~\cite{tesseract} demonstrated space/time bias in malware
evaluation; and Arp et al.~\cite{arp} distilled recurring experimental pitfalls.
Axelsson's base-rate analysis~\cite{axelsson} bounds achievable precision at the
$\sim$0.1\% phishing prevalence of a raw CT stream. Blocklist measurement
work~\cite{bell,phishtime,sunrise} quantifies the coverage and delay properties we
rely on when interpreting live results. Our study instantiates these critiques for
the phishing-domain setting with a concrete, reusable removal protocol and an
information-theoretic gauge for the dominant confound.

\subsubsection{Scope of claims}
Table~\ref{tab:pos} positions this paper against its closest neighbours. We do not
claim novelty in applying ML to CT logs---Phish-Hook and the pipeline of Drichel et
al.\ predate us on that surface---nor in scoring domains from infrastructure
evidence, where PREDATOR and EXPOSURE are canonical. What none of these systems
does, and what this paper adds, is (i) quantifying how much of the measured accuracy
on this surface comes from corpus assembly rather than the attack, (ii) removing that
portion by construction before training, and (iii) reporting a live deployment whose
evaluation survives the same scrutiny. The contribution is a correctly measured
account of what CT-stream phishing detection achieves once its evaluation is honest,
together with the protocol that makes such measurement repeatable.

\section{Background}

\subsection{Certificate Transparency as a Detection Surface}
Browsers require every publicly trusted TLS certificate to appear in append-only,
Merkle-verifiable CT logs~\cite{rfc6962}, and attackers increasingly obtain free
automated certificates within minutes of registering a domain. The certificate
therefore becomes publicly visible before any phishing page is served, giving a
CT-stream detector a structural latency advantage over reactive blocklists, whose
median response is measured in hours to days~\cite{bell,phishtime}. This advantage
is a property of the collection surface and holds regardless of classifier quality.

\subsection{Phishing-Domain Classification}
String models assign risk from the domain name alone. Lexical-feature
classifiers~\cite{garera,blum} feed engineered statistics (length, entropy, digit
ratio, token counts) to conventional learners such as gradient-boosted
trees~\cite{xgboost}; representation learners such as URLNet~\cite{urlnet} and
URLTran~\cite{urltran} consume raw characters. Because typosquats differ from their
targets by single characters~\cite{homograph,kintis}, character-level input is the
standard choice, and we follow it.

\subsection{Base Rates and Ground Truth}
At CT-stream prevalence ($\sim$0.1\% phishing), even a 1\% false-positive rate implies
alert queues dominated by benign domains~\cite{axelsson}, so threshold placement and
precision reporting require care. Ground truth is equally delicate: blocklists lag
issuance by design~\cite{sunrise}, so a detector that fires at issuance cannot be
validated by feeds that have not yet ingested the domain---a structural fact that
shapes how Sec.~\ref{sec:live} reports live results.

\section{Data and Confound Control}
\label{sec:data}

\subsection{Collection and Normalization}
Phishing-labelled candidates come from OpenPhish (research tier) and URLhaus (CC0);
benign candidates from a Tranco snapshot~\cite{tranco} (retrieved 2026-07-13, ranks
1,000--200,000, seed 42, recorded in a manifest), with Cisco Umbrella as fallback.
Live candidates and all certificate features are drawn from public CT logs (Google
Argon/Xenon, Cloudflare Nimbus) through the read-only RFC~6962
\texttt{get-entries} interface. VirusTotal and an aggregated public blocklist serve
only as post-hoc alert-labelling oracles, never as training input.

Every host or URL is reduced to its registrable domain using a SHA-256-pinned
snapshot of the Public Suffix List, with the private section included deliberately:
the attacker-controlled unit under a free hosting suffix is the registrable, so
\texttt{evil.pages.dev} is preserved intact. The identical normalization runs at
corpus build and at live inference, so training strings are byte-identical to scoring
strings and no train/inference skew is introduced.

If phishing feeds are mostly dead while benign top-list domains are mostly alive, any
infrastructure-aware model would learn aliveness instead of maliciousness. A
class-blind liveness gate therefore filters both classes identically---a domain
passes if DNS resolves and one TLS handshake yields a leaf certificate---and
per-class pass rates are logged (80.1\% phishing, 81.4\% benign; class-blind by
construction).

\textbf{Ethics.} The unit of study is a domain string with derived features: no human
subjects, no PII beyond already-public CT data, and no page content is ever fetched.
Contact with potentially malicious hosts is limited to a single passive TLS handshake
per unique host with a fixed timeout, sending no application-layer data. Enrichment
queries concern the domain, not the host.

\subsection{Two Confounds, Measured Then Removed}
Pairing a phishing feed with a benign top-list opens two leaks. (i)~The TLD
shortcut: popularity lists skew toward \texttt{.com} and legacy TLDs while phishing
spans cheap registries and free hosting suffixes, inviting the rule ``rare TLD
$\Rightarrow$ phishing.'' (ii)~The source-format artifact, the larger of the two:
benign sources supply bare registrables while phishing feeds supply URL-derived,
often multi-label hostnames. Both are one species: features that separate the
sources by construction masquerading as features that separate the classes.

Rather than asserting these away, we gauge them: the mutual information
$I(\text{label};\text{TLD})$ in bits (computed with private suffixes counted as
TLDs, since free suffixes such as \texttt{pages.dev} concentrate phishing), and the
single-feature AUCs of \texttt{domain\_length} and \texttt{char\_entropy}. The
format artifact is stark in isolation: on the raw host field a lone
\texttt{domain\_length} ruler scores AUC 0.887, driven in part by multi-label
hostnames---67\% of raw phishing rows carry three or more dot-labels against 8\% of
benign. Normalizing to the registrable removes that multi-label component, but length
itself survives normalization (registrable-length AUC $\approx$0.76 on the same rows)
and collapses to chance only under explicit length matching: across the graduated
corpora the length ruler falls 0.831/0.705/0.504 (Fig.~\ref{fig:ablate}). The
collapse is therefore driven by matching, not by normalization alone.

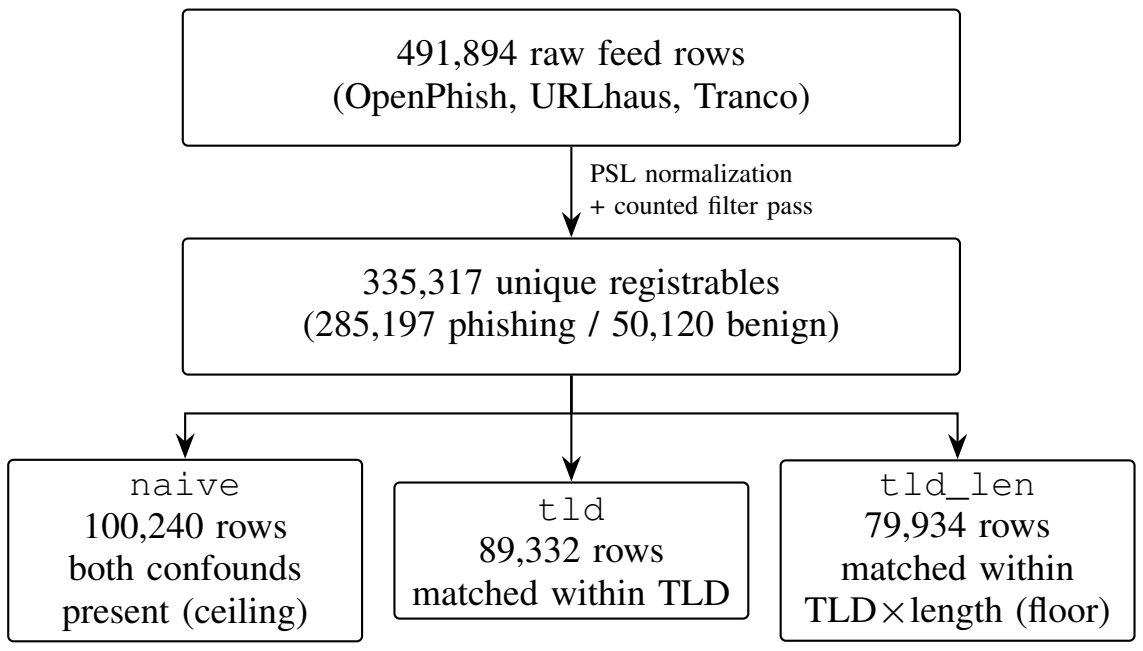
\begin{figure}[!t]
\centering
\begin{tikzpicture}[font=\scriptsize, >=Stealth,
  box/.style={draw, rounded corners=1pt, align=center, inner sep=2pt,
              text width=2.2cm, minimum height=0.9cm},
  wide/.style={box, text width=5.0cm}]
\node[wide] (raw) {491,894 raw feed rows\\(OpenPhish, URLhaus, Tranco)};
\node[wide, below=6mm of raw] (uniq) {335,317 unique registrables\\(285,197 phishing / 50,120 benign)};
\node[box, below=7mm of uniq] (tld) {\texttt{tld}\\89,332 rows\\matched within TLD};
\node[box, left=2mm of tld] (naive) {\texttt{naive}\\100,240 rows\\both confounds present (ceiling)};
\node[box, right=2mm of tld] (tldlen) {\texttt{tld\_len}\\79,934 rows\\matched within TLD$\times$length (floor)};
\draw[->] (raw) -- node[right, font=\tiny, align=left] {PSL normalization\\+ counted filter pass} (uniq);
\draw[->] (uniq.south) -- ++(0,-2.5mm) -| (naive.north);
\draw[->] (uniq.south) -- (tld.north);
\draw[->] (uniq.south) -- ++(0,-2.5mm) -| (tldlen.north);
\end{tikzpicture}
\caption{Graduated corpus construction. All three corpora share sources, seed, and
extractor and differ only in the benign/phishing pairing, so any metric change across
them is attributable to the removed confound. Each corpus is frozen with per-file
SHA-256 manifests.}
\label{fig:corpus}
\end{figure}

After normalization we construct a graduated corpus series (Fig.~\ref{fig:corpus})
from identical sources, seed, and extractor, varying only the benign/phishing
pairing so that any metric movement is attributable to the control:
\texttt{naive} (no matching; the inflated ceiling), \texttt{tld} (matched within TLD;
shortcut removed, length left in), and \texttt{tld\_len} (matched within
TLD$\times$SLD-length bin; the conservative floor). All corpora are frozen with
per-file SHA-256 in a manifest recording feed snapshots, counts, timeouts, and PSL
provenance. From 491,894 raw rows, one counted filter pass yields 335,317 unique
registrables (285,197 phishing / 50,120 benign); the matched corpora hold 100,240
(\texttt{naive}), 89,332 (\texttt{tld}), and 79,934 (\texttt{tld\_len}) rows.

Reducing both classes to registrables has a stated scope consequence: the string
model sees registrable-intrinsic phishing only (typosquats, DGA-like second-level
domains, risky TLDs) and cannot observe subdomain abuse such as
\texttt{paypal.login.evil.com}, because the benign source offers no subdomain data to
match against. We treat this as a scope boundary, not a hidden weakness.

\section{Multimodal Detection Architecture}
\label{sec:arch}

\begin{figure*}[!t]
\centering
\resizebox{\textwidth}{!}{%
\begin{tikzpicture}[font=\scriptsize, >=Stealth, node distance=4mm,
  box/.style={draw, rounded corners=1pt, align=center, inner sep=2pt,
              text width=2.2cm, minimum height=0.9cm},
  hbox/.style={box, text width=2.9cm},
  lab/.style={font=\scriptsize\itshape}]
\node[box] (logs) {public CT logs\\(Argon, Xenon, Nimbus)\\RFC 6962};
\node[box, right=of logs] (coll) {collector};
\node[box, right=of coll] (psl) {PSL registrable normalization};
\node[box, right=of psl] (gate) {class-blind liveness gate};
\node[hbox, right=10mm of gate] (h3) {character transformer\\(confound-controlled)};
\node[hbox, above=2mm of h3] (h2) {threat-intelligence GBM\\(10 lexical features)};
\node[hbox, above=2mm of h2] (h1) {certificate/graph anomaly\\(isolation forest)};
\node[hbox, below=2mm of h3] (h4) {certificate-profile head\\(issuer, validity, wildcard)};
\node[hbox, below=2mm of h4] (h5) {enrichment head\\(age, registrar, ASN)};
\node[box, right=10mm of h3] (fuse) {logistic meta-learner\\(3 parameters)};
\node[box, right=of fuse] (alerts) {ranked alerts;\\campaign clustering};
\node[box, below=1.7cm of psl] (gauge) {confound gauges:\\$I(\mathrm{label};\mathrm{TLD})$, ruler AUCs};
\node[box, right=of gauge] (corp) {graduated corpora:\\\texttt{naive}/\texttt{tld}/\\\texttt{tld\_len}};
\node[lab, above=3mm of coll] {(a) collection \& normalization};
\node[lab, above=3mm of h1] {(c) signal heads};
\node[lab, above=3mm of fuse] {(d) fusion};
\node[lab, above=3mm of gauge.north east, anchor=south] {(b) confound control (training time)};
\draw[->] (logs) -- (coll);
\draw[->] (coll) -- (psl);
\draw[->] (psl) -- (gate);
\foreach \h in {h1,h2,h3,h4,h5} {
  \draw[->] (gate.east) -- (\h.west);
  \draw[->] (\h.east) -- (fuse.west);
}
\draw[->] (fuse) -- (alerts);
\draw[->, dashed] (gauge) -- (corp);
\draw[->, dashed] (corp.east) -- (h5.west);
\end{tikzpicture}}
\caption{System architecture. Solid arrows trace the live scoring path: certificates
from public CT logs are reduced to registrable domains, pass a class-blind liveness
gate, and are scored by five signal heads whose calibrated outputs a three-parameter
logistic meta-learner fuses into ranked alerts. Dashed arrows trace the training-time
path: confound gauges drive construction of the graduated corpora
(\texttt{naive}/\allowbreak\texttt{tld}/\allowbreak\texttt{tld\_len}) on which the
supervised heads are
trained out-of-fold, with the final fusion split held out.}
\label{fig:arch}
\end{figure*}
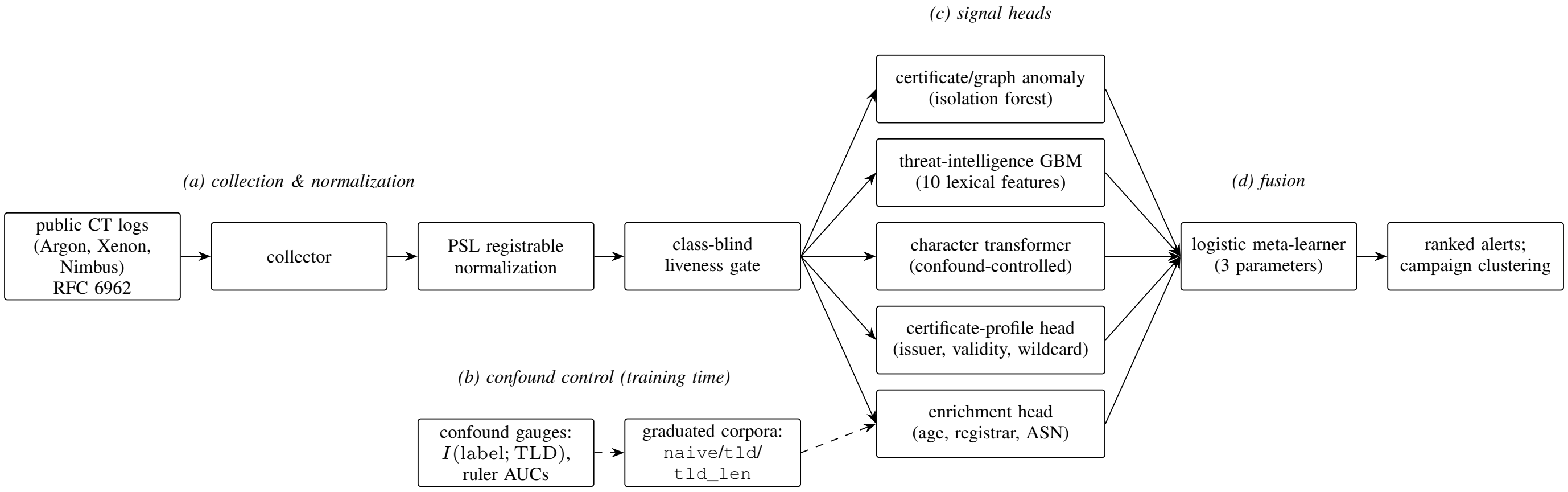

Fig.~\ref{fig:arch} shows the pipeline. Certificates stream from public logs into
the collector, are normalized to registrables, and pass the liveness gate. Five
signal heads then score each domain: (1)~a character transformer~\cite{vaswani} over
the registrable string, trained on the confound-controlled corpora; (2)~a
\emph{threat-intelligence model}, gradient-boosted trees~\cite{xgboost} over ten
external-list-derived lexical features; (3)~an unsupervised certificate/graph anomaly
score (isolation forest~\cite{isoforest}); (4)~a supervised certificate-profile head
over issuer, validity window, and wildcard structure; and (5)~a supervised enrichment
head over registration age with an age-known indicator, registrar and country risk,
IP count, and curated ASN reputation. Supervised heads are trained out-of-fold on the
calibration split, and a three-parameter logistic meta-learner fuses the five scores
on a held-out split, keeping the final evaluation leakage-free. The character models
are trained once per corpus tier so any accuracy difference across tiers is
attributable to corpus construction alone.

\section{Experiments and Results}
\label{sec:results}

Unless stated otherwise, experiments use seed 42; headline numbers are also reported
as mean $\pm$ std over five split seeds. The evaluation pool is mid-accumulation (696
phishing / 4,239 benign), so absolute values are preliminary while the findings,
which reinforce one another, are stable.

\subsection{Confounds Carry Most of the Naive Signal}
\label{sec:vi-a}
\begin{figure}[tbp]
\centering
\begin{tikzpicture}
\begin{axis}[
  ybar, bar width=5pt, width=\columnwidth, height=5.4cm,
  ymin=0.45, ymax=1.0, ytick={0.5,0.6,0.7,0.8,0.9}, ylabel={ROC-AUC},
  symbolic x coords={naive,tld,tldlen}, xtick=data,
  xticklabels={naive,tld,tld\_len}, enlarge x limits=0.25,
  legend style={at={(0.5,1.02)}, anchor=south, legend columns=3,
                font=\tiny, draw=none},
  nodes near coords,
  every node near coord/.append style={font=\tiny, rotate=90, anchor=west,
      /pgf/number format/fixed, /pgf/number format/precision=3},
  tick label style={font=\footnotesize}, label style={font=\footnotesize},
]
\addplot[fill=blue!60] coordinates {(naive,0.851) (tld,0.694) (tldlen,0.618)};
\addplot[fill=orange!75] coordinates {(naive,0.831) (tld,0.705) (tldlen,0.504)};
\addplot[fill=green!50!black] coordinates {(naive,0.809) (tld,0.670) (tldlen,0.510)};
\draw[dashed,gray] (rel axis cs:0,0.0909) -- (rel axis cs:1,0.0909)
  node[above left, font=\tiny] {chance};
\legend{Trained model, length alone, entropy alone}
\end{axis}
\end{tikzpicture}
\caption{Confound collapse under graduated matching. The trained model falls from
AUC 0.851 to 0.618 as the corpus moves from \texttt{naive} to \texttt{tld\_len},
while the two single-feature rulers that nearly match it on naive data collapse to
chance---about two thirds of the naive above-chance signal was corpus construction,
not phishing.}
\label{fig:ablate}
\end{figure}
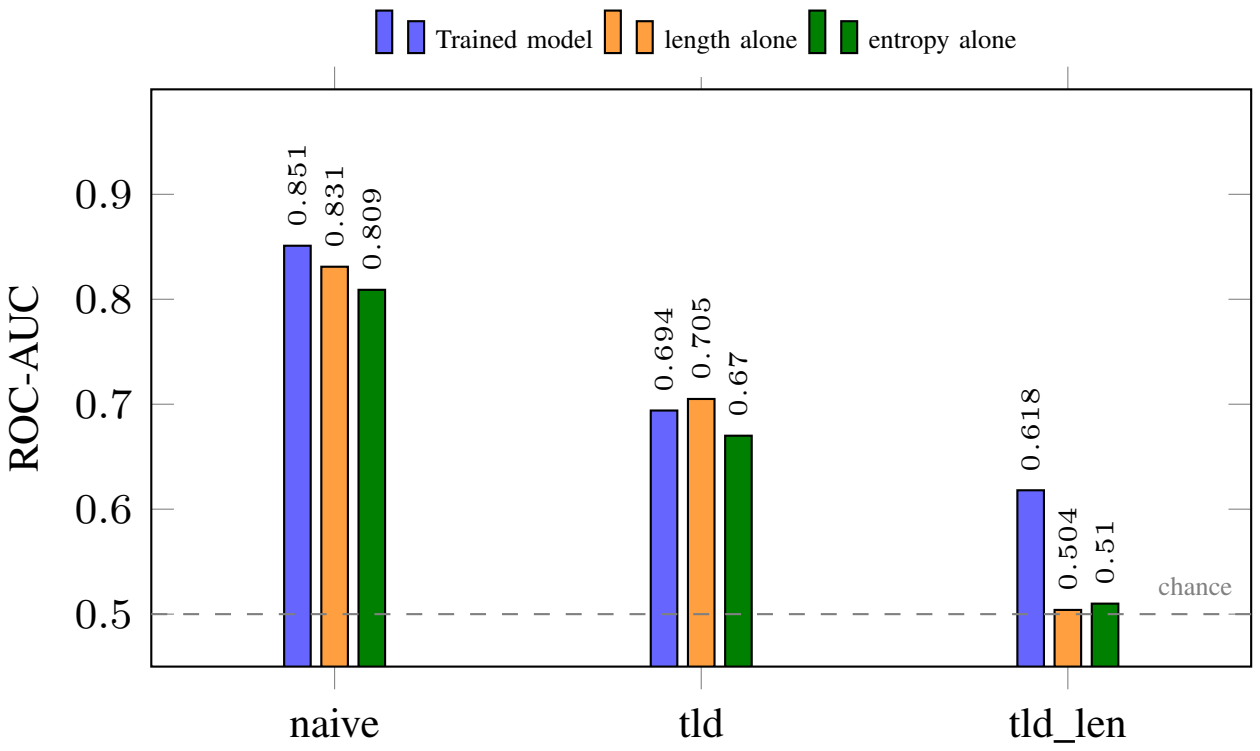

We train the threat-intelligence model on each corpus tier and compare it with
single-feature rulers (Fig.~\ref{fig:ablate}). Two further gauges track the same
collapse: \texttt{char\_entropy} alone falls 0.809/0.670/0.510 across the tiers, and
$I(\text{label};\text{TLD})$ drops from 0.408 bits on \texttt{naive} to zero once TLD
is matched.

Three readings follow. (a)~On naive data a length ruler nearly equals the trained
model (0.831 vs.\ 0.851), and 66\% of the above-chance signal vanishes under
matching. (b)~The engineered features never carried the naive number: the best single
feature reaches 0.62, and the model's 0.851 arises from interactions among length,
entropy, and TLD. (c)~Partial control can manufacture signal:
\texttt{edit\_distance} rises from 0.51 to 0.58 under TLD-only matching, then
collapses under full matching---so matching must be complete or it invents the
appearance of feature signal.

\subsection{Architecture Parity on Honest Data}
\label{sec:vi-b}
A URLNet-style character CNN~\cite{urlnet} ($\approx$675k parameters) and our
character transformer are trained under an identical protocol on the \texttt{naive}
and \texttt{tld} corpora and scored on the aliveness-matched evaluation set (mixed /
OpenPhish-only AUC): CNN-naive 0.731 / 0.854, CNN-tld 0.667 / 0.760,
transformer-tld 0.645 / 0.731 (own-test AUCs 0.933, 0.832, $\sim$0.76).

The naive-trained CNN looks best, but only because it exploits the evaluation set's
residual length imbalance (evaluation \texttt{registrable\_length} AUC 0.63): it
learned that long strings imply phishing and carries the shortcut into
deployment-style evaluation, where any residual imbalance rewards it. Confound
exploitation is thus a deployment liability, not merely a training artifact. Once
training data is honest, CNN and transformer are statistically indistinguishable
(0.667 vs.\ 0.645, overlapping confidence intervals). We caution that this is an
underpowered comparison rather than a demonstration of parity: a paired-bootstrap
power analysis on the evaluation pool ($n=4{,}935$; 696 positives) puts the minimum
detectable AUC difference at 0.026 at 80\% power, and the observed CNN--transformer
gap falls below that threshold with a 95\% confidence interval spanning zero. The
honest reading is that no architecture advantage is \emph{visible} once the data is
clean---not that none exists---so a detector's contribution should not be claimed to
rest on architecture choice without a larger evaluation.

\subsection{Where the Signal Lives: the Fused Stack}
\label{sec:vi-c}
Fusing the three string-side signals alone (lexical, threat-intel, anomaly) gives the
honest string-only reference point: within-TLD macro-AUC $0.569\pm0.009$ over five
seeds. We quote within-TLD as the primary metric because the evaluation set retains
residual $I(\text{label};\text{TLD})\approx 0.2$ bits, so the pooled ROC-AUC
($0.705\pm0.004$, 95\% CI 0.672--0.738) partly re-reads TLD imbalance through the
threat-intel model's TLD features; the pooled figure must never be quoted alone. As a
transparency check, \texttt{domain\_age\_hours} reaches single-feature AUC 0.746
(95\% CI 0.717--0.772) on this pool, and the three string-side signals do not consume
it, so this string-only reference is not an age proxy---a property that no longer
holds once the enrichment head is added, as the ablation below shows.

\begin{table}[tbp]
\caption{The multimodal stack (held-out split, \textbf{seed 42}; the five-seed means
0.569/0.701 appear in Table~\ref{tab:agestrat}). Within-TLD macro-AUC rises
0.566$\rightarrow$0.700 with TLD held constant; the confound audit
(Tables~\ref{tab:ablate}--\ref{tab:agestrat}) attributes about 70\% of the five-seed
rise (0.091 of 0.132 AUC) to registration age. The bracketed row retains non-transferable
features and is not the headline (see text).}
\label{tab:stack}
\centering
\resizebox{\columnwidth}{!}{%
\footnotesize
\begin{tabular}{@{}lcccc@{}}
\toprule
Stack & Pooled & W/in-TLD & OpenPhish & PR-AUC \\
\midrule
3-signal (string-only) & 0.704 & 0.566 & 0.807 & 0.404 \\
4-signal (+cert profile) & 0.737 & 0.614 & 0.819 & 0.399 \\
\textbf{5-signal, transfer-safe} & \textbf{0.804} & \textbf{0.700} & \textbf{0.914} & 0.511 \\
(5-signal, non-transf. feats.) & (0.825) & (0.733) & (0.927) & (0.606) \\
\bottomrule
\end{tabular}}
\end{table}

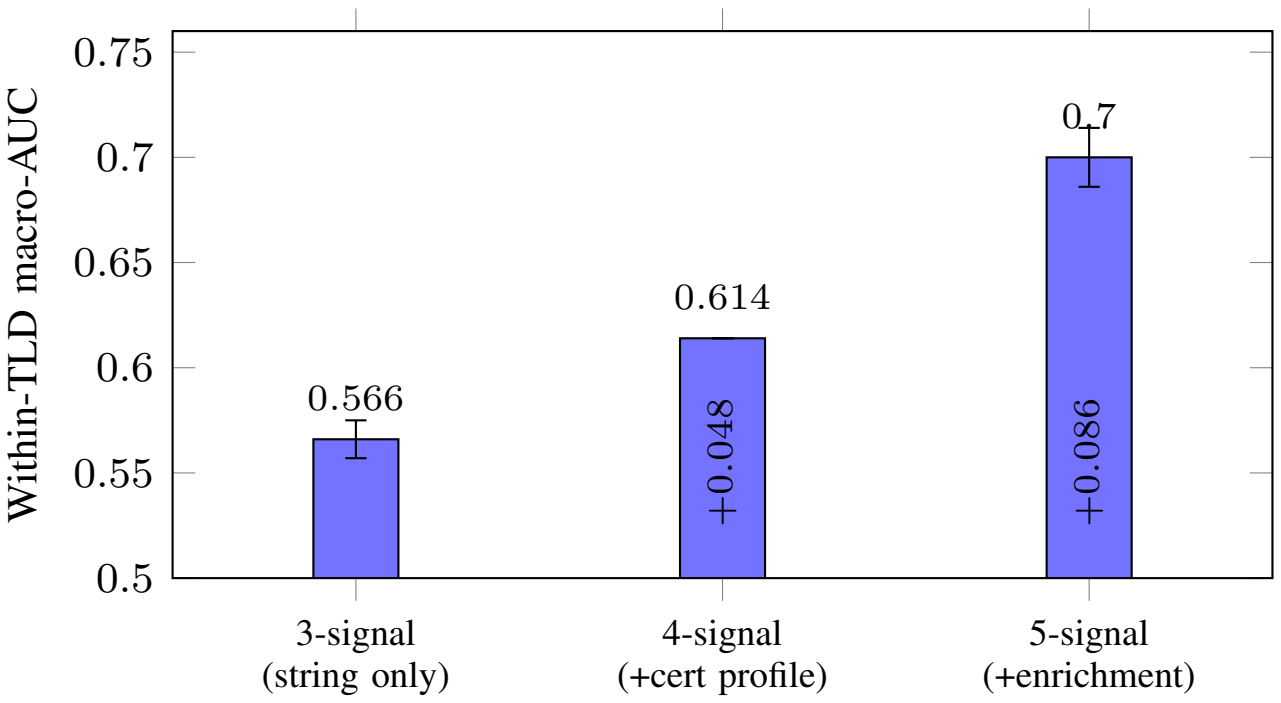
\begin{figure}[tbp]
\centering
\begin{tikzpicture}
\begin{axis}[
  ybar, bar width=16pt, width=\columnwidth, height=5.2cm,
  ymin=0.5, ymax=0.76, ytick={0.5,0.55,0.6,0.65,0.7,0.75},
  ylabel={Within-TLD macro-AUC},
  symbolic x coords={s3,s4,s5}, xtick=data,
  xticklabels={3-signal (string only), 4-signal (+cert profile), 5-signal (+enrichment)},
  xticklabel style={font=\scriptsize, text width=1.9cm, align=center},
  enlarge x limits=0.25,
  nodes near coords,
  every node near coord/.append style={font=\scriptsize, yshift=2pt,
      /pgf/number format/fixed, /pgf/number format/precision=3},
  tick label style={font=\footnotesize}, label style={font=\footnotesize},
]
\addplot[fill=blue!55, error bars/.cd, y dir=both, y explicit]
  coordinates {(s3,0.566) +- (0,0.009) (s4,0.614) +- (0,0) (s5,0.700) +- (0,0.014)};
\node[font=\scriptsize, text=black, rotate=90, anchor=center] at (axis cs:s4,0.555) {$+0.048$};
\node[font=\scriptsize, text=black, rotate=90, anchor=center] at (axis cs:s5,0.555) {$+0.086$};
\end{axis}
\end{tikzpicture}
\caption{Each added evidence head raises the honest (within-TLD) number. Bars are
seed-42 within-TLD macro-AUC; whiskers show $\pm1$ std over split seeds 42--46 where
measured. The vertical in-bar labels are the \emph{within-TLD} step-ups, both
positive and significant under paired bootstrap (4-vs-3 $+0.048$ [CI
$+0.026,+0.076$]; 5-vs-4 $+0.086$ [CI $+0.057,+0.129$]); the corresponding
\emph{pooled} step-ups are $+0.033$ and $+0.068$. The confound audit
(Tables~\ref{tab:ablate}--\ref{tab:agestrat}) attributes about 70\% of the five-seed
rise (0.091 of 0.132) to registration age.}
\label{fig:lift}
\end{figure}

The response to a string information ceiling is to add the infrastructure evidence
the collector already computes (Table~\ref{tab:stack}). Each head yields a
significant paired gain (Fig.~\ref{fig:lift}): on the seed-42 split the held-out
within-TLD macro-AUC rises from 0.566 (string-only) through 0.614 ($+$cert profile)
to 0.700 ($+$enrichment), with within-TLD step-ups of $+0.048$ [CI $+0.026,+0.076$] and
$+0.086$ [CI $+0.057,+0.129$] (the corresponding pooled step-ups are $+0.033$ and
$+0.068$); five-seed within-TLD is $0.701\pm0.013$.

\begin{table}[tbp]
\caption{Enrichment-head ablations under the out-of-fold protocol. All values are
mean$\pm$std over the five split seeds 42--46. Removing registration age accounts for
about 70\% of the within-TLD gain (it drops 0.701 to 0.610, i.e.\ 0.091 of the 0.132
gain over the 0.569 string-only baseline); registrar/country risk is inert and
ASN/IP cost at most 0.009.}
\label{tab:ablate}
\centering
\footnotesize
\begin{tabular}{@{}lcc@{}}
\toprule
Variant & Within-TLD AUC & Age-macro AUC \\
\midrule
Full 5-signal & $0.701\pm0.013$ & $0.719\pm0.015$ \\
\quad$-$ age \& age-known & $0.610\pm0.007$ & $0.676\pm0.013$ \\
\quad$-$ registrar/country risk & $0.703\pm0.015$ & $0.716\pm0.016$ \\
\quad$-$ ASN reputation & $0.699\pm0.013$ & $0.717\pm0.015$ \\
\quad$-$ IP count & $0.692\pm0.012$ & $0.709\pm0.015$ \\
Cert-profile only (no enrich.) & $0.608\pm0.006$ & $0.673\pm0.013$ \\
\bottomrule
\end{tabular}
\end{table}

A confound audit, however, shows that most of this lift is a single feature.
Table~\ref{tab:ablate} ablates the enrichment head: removing registration age (with
its age-known indicator) drops within-TLD AUC from 0.701 to 0.610---about 70\% of the
way back to the string-only 0.569, i.e.\ the age feature accounts for 0.091 of the
0.132 gain. The residual within-TLD $+0.041$ sits level with the
certificate-profile-only stack (0.608) and is carried by the certificate-profile
head, whose own within-TLD step-up is significant ($+0.048$ [CI $+0.026,+0.076$]);
removing registrar/country risk, ASN
reputation, or IP count instead costs at most 0.009, and registrar/country risk costs
nothing, so we do \emph{not} claim that any of those three carries the gain. One
caveat we did not test: the certificate-profile features (issuer, validity window)
may themselves correlate with registration age---freshly registered domains favour
particular issuers and short validity windows---so part of the $+0.041$ cert-profile
residual could also be age.

\begin{table}[tbp]
\caption{Age-stratified held-out ROC-AUC (mean over split seeds 42--46; seed-42
bootstrap 95\% CI for the 5-signal stack). Known-age quartile bins plus an
age-unknown bin. The four per-bin columns are pooled AUC within each age bin;
the bottom three rows are within-TLD macro-AUC. The oldest known-age quartile
(Q4) is omitted: it holds only 26 phishing positives against 870 benign---too few for
a stable within-bin AUC. The age-matched step-up (bottom row, $+0.088$ five-seed
mean) has a seed-42 paired-bootstrap 95\% CI of $[+0.048,+0.161]$ over 348 age-matched
phishing/benign pairs (696 rows).}
\label{tab:agestrat}
\centering
\resizebox{\columnwidth}{!}{%
\footnotesize
\begin{tabular}{@{}lccc@{}}
\toprule
Age bin ($n_{\mathrm{pos}}/n_{\mathrm{neg}}$) & 3-sig. & 5-sig.\ [95\% CI] & $\Delta$ \\
\midrule
Q1 youngest ($201/695$) & 0.576 & 0.761 [0.73, 0.83] & $+0.185$ \\
Q2 ($90/806$) & 0.607 & 0.689 [0.64, 0.79] & $+0.082$ \\
Q3 ($57/839$) & 0.522 & 0.583 [0.38, 0.62] & $+0.061$ \\
unknown ($322/1029$) & 0.822 & 0.843 [0.82, 0.89] & $+0.021$ \\
\midrule
age-bin macro & 0.632 & 0.719 & \\
within-TLD (ref.) & 0.569 & 0.701 & $+0.132$ \\
within-TLD, age-matched & 0.488 & 0.576 & $+0.088$ \\
\bottomrule
\end{tabular}}
\end{table}

Age-stratification (Table~\ref{tab:agestrat}) tells the same story from the other
side: the 5-vs-3 gap is largest in the youngest-domain quartile ($+0.185$) and
smaller in the older quartiles ($+0.082$, $+0.061$, $+0.021$). Age-matching the
evaluation
set reduces the headline within-TLD gain from $+0.132$ to $+0.088$ (five-seed mean;
on the primary seed-42 split $+0.098$, paired-bootstrap 95\% CI $[+0.048,+0.161]$
over 348 age-matched pairs, 696 rows; 348 of the pool's 696 positives found an
age-matched benign counterpart), so the step-up is small but
significantly above zero. The model still sees age variation \emph{within} each bin,
so part of this residual is itself residual age. Finer binning cannot resolve that
here: of eight known-age octiles only the youngest four hold $\ge$20 phishing
positives (phishing is overwhelmingly young), and within those the step-up persists
($+0.18$, $+0.10$, $+0.16$, $+0.03$) with no clean downward trend, while the older
four octiles cannot be scored. The infrastructure stack therefore mainly detects
\emph{young} domains, and ``young'' separates our classes because phishing domains
are freshly registered while benign domains are sampled from a popularity list
(Sec.~\ref{sec:data}).

Two further observations. The age-unknown bin is label-correlated---46\% of phishing
versus 24\% of benign domains have unknown registration age---so the age-known
indicator partly re-encodes the label. Its high string-only AUC (0.822), which
otherwise conflicts with the $\sim$0.57 string-only reference (which is the
\emph{within-TLD} figure, whereas the per-bin columns are pooled), has a concrete
cause that is \emph{itself a confound}: the unknown-age bin is dominated on the
phishing side by free application-hosting suffixes (\texttt{pages.dev} 21\%,
\texttt{github.io} 10\%, \texttt{blogspot.com} 9\%; WHOIS age is undefined for these
private-suffix registrables) and on the benign side by country-code TLDs
(\texttt{.ru} 15\%, \texttt{.de} 11\%, \texttt{.io} 6\%). The bin thus separates on a
suffix/TLD composition difference---exactly the source-format and TLD confound this
paper sets out to remove---not on an independent, genuine signal; pooled within this
unbalanced bin it is not TLD-controlled. Finally, the oldest known-age quartile is
omitted from Table~\ref{tab:agestrat}
for want of positives (26 phishing against 870 benign). The honest reading is narrower
than ``infrastructure evidence is where detection lives'': registration age carries
most of the detectable signal that survives confound control, and it is entangled with
the benign sampling design (Sec.~\ref{sec:disc}).

\textbf{Transfer-safety as a finding.} Scoring a 13,361-registrable live run revealed
why in-distribution headroom does not transfer until features are audited against the
deployment distribution: \texttt{hours\_since\_issuance} varies on the evaluation pool
(median 902\,h) but is near-constant live (median 2.1\,h, since scoring happens at
issuance), and graph counts are incommensurable across population scales
(\texttt{cert\_reuse\_partner\_count} eval $p_{95}=0$ vs.\ live $p_{95}=11$), so an
unaudited head scored \texttt{amazon.com} as an extreme outlier (anomaly 0.997). The
shipped head keeps only per-domain-intrinsic features; the bracketed row in
Table~\ref{tab:stack} is the $\sim$0.03 of apparent within-TLD accuracy that this
discipline gives up. Counterfactual re-scoring confirms the repair: platform apexes
left the alert set (\texttt{amazon.com} 0.96$\rightarrow$0.24) while phishing-style
alerts scored higher (0.92$\rightarrow$0.97) and alert volume fell
376$\rightarrow$317.

\subsection{Failure Modes Trace Back to the Confound}
At the max-F1 threshold (recall 0.53, FPR 0.21), both error directions run through
the lexical signal. Missed phishing is short (12.7 characters vs.\ 25.0 for caught
phishing) with weak lexical scores (true-positive mean 0.79 vs.\ false-negative
0.38); flagged benign is long (18.1 vs.\ 12.0 characters), e.g.\ a long
multi-word product-catalogue domain. In one line: the system did not learn
``phishing''---it learned ``long or complex string''---and both failure directions are
that confound at work.

\subsection{Robustness and Stability}
\label{sec:vi-e}
\textit{Homoglyphs.} Mapping confusable Unicode characters to a dedicated
\texttt{[UNI]} token shifts the score $+0.073$ on fully homoglyphic inputs versus
$+0.033$ for a random-ASCII control (a token-specific increment of
$\approx+0.040$, direction and specificity confirmed); a single-character swap moves
the score only $+0.010$, so minimal-substitution evasion remains a limitation we
state rather than hide~\cite{homograph}. \textit{Stability.} A correctness audit found
and fixed eight implementation bugs, including a collector that silently skipped
88--95\% of certificates; regenerating every headline afterwards moved metrics by
less than 0.005 AUC (graduated series 0.851/0.695/0.616 $\rightarrow$
0.851/0.694/0.618) with frozen corpus files byte-identical throughout. Movements of
0.001--0.004 AUC under eight fixes, alongside $\pm$0.003--0.014 seed variance,
bracket the results' sensitivity to implementation detail.

\section{Live Deployment}
\label{sec:live}

The transfer-safe five-signal stack ran continuously for 8.6 hours, scoring 40,446
rows covering 32,902 unique registrables and raising 974 unique alerts (2.96\%) at a
fixed high threshold.

\textbf{Automated oracles at issuance time.} Freshly issued CT domains predate
scanner and feed ingestion by construction: VirusTotal returns zero detections across
the 98 cached alerts, and five independent feeds~\cite{bell} return zero on the
labelled subset. This is the expected behaviour of a detector that scores at
issuance---by construction earlier than feed ingestion---so registrable-level
precision cannot be established by automated oracles here, and the base-rate
ceiling~\cite{axelsson} from an earlier run ($\sim$5\% precision at $\sim$0.1\%
prevalence) bounds any operating point. Zero feed hits at scoring time is consistent
with early detection but is not itself evidence of lead time, which we have not
measured.

\textbf{Objective campaign structure.} The alert set carries computable
coordinated-abuse structure requiring no subjective labels: templated issuance
clusters of sequential or algorithmic siblings certified within the same short window
(\texttt{mm99m\{1..9\}.com}, \texttt{aqsmimg40\#\#.sbs}, bare-numeric
\texttt{\#\#\#\#\#\#\#.com}) and a gambling/betting-spam campaign of related lottery,
football, and livestream domains across \texttt{.asia}/\texttt{.xyz}/\texttt{.cyou}.
In total 55/974 (5.6\%) of alerts fall inside such clusters, and 0/974 are
cloud-platform apexes---the contamination that dominated pre-audit runs is absent at
10$\times$ scale, independently validating the transfer-safe pruning. We label these
clusters what the evidence supports: coordinated abuse infrastructure not listed by
public feeds at scoring time. These alerts are suspicious but \emph{not} confirmed
phishing, and we have not measured how far ahead of the blocklists, if at all, they
were surfaced---lead time is future work. A sample-size lesson rounds out the account:
a 40-minute run placed 27.7\% of alerts in clusters, but the share fell to 5.6\% at
10$\times$ scale, because the clusters are a small fixed set while volume grows with
traffic.

\section{Discussion and Limitations}
\label{sec:disc}

For practice, the numbers mean a defender should calibrate expectations for
string-only classifiers facing a distribution without source-format and TLD
imbalances: the honest string-only reference here is within-TLD AUC near 0.57. The
detection capacity that survives confound control is real but narrow---it is
concentrated mainly in registration age (about 70\% of the fused gain), with a
smaller, significant certificate-profile contribution---and must be audited against
the live distribution before any in-distribution headroom is trusted.

Limitations, stated plainly: (L1)~registrable-only scope---subdomain abuse is
invisible by construction (Sec.~\ref{sec:data}); (L2)~a residual
popularity-vs-attacker-vocabulary distinction remains entangled with real signal, so
models beating the 0.62--0.70 bracket should be checked against it; (L3)~the
supervised heads are trained on the aliveness-matched pool, so the five-signal figure
is achievable headroom given target-distribution labels, and the alert threshold needs
live calibration; (L4)~robustness to single-character homoglyph substitution is limited
(Sec.~\ref{sec:vi-e}); (L5)~the evaluation pool is mid-accumulation, and a definitive
run at the target positive count is future work.

\textbf{(L6)~Registration age is a sampling artifact as much as a signal.} Our audit
finds that age carries most (about 70\%) of the infrastructure gain
(Sec.~\ref{sec:vi-c}), but benign domains are drawn from a popularity top-list and are
therefore old and well established, while phishing domains are freshly registered. Age
thus separates the classes partly \emph{because of} how the benign set was sampled. In
deployment, where benign CT traffic includes newly issued certificates for new-but-%
legitimate domains, age discrimination will be substantially weaker than it is on this
pool, so the five-signal within-TLD figure should be read as an upper bound rather than
an expected operating value. Closing this gap---by sampling benign domains matched on
registration age, or by collecting benign CT traffic from the live stream---is the
most important item of future work this study identifies.

\textbf{(L7)~Label validity.} URLhaus tracks malware-distribution URLs rather than
phishing specifically, and both feeds include compromised legitimate sites alongside
attacker-registered domains. Malware-only or mislabelled positives, and compromised
legitimate domains whose registrable looks benign, weaken the string signal in
particular, so the string-only ceiling we report may be pessimistic for phishing
proper. A hand audit of a 150-row stratified sample
(\texttt{results/label\_audit\_sample.csv}) is planned to quantify this; it has not
yet been performed.

\section{Conclusion}

Measured on a live Certificate Transparency stream under a confound-control protocol,
most of the apparent string-only accuracy on our corpora traces to corpus
construction: a lone length feature nearly matches a trained model on naively
assembled data, two thirds of that signal disappears under graduated matching, and
once the data is honest no architecture advantage is visible at the current sample
size. The detection capacity that survives is concentrated mainly in registration age
(about 70\% of the fused gain) rather than in richer infrastructure evidence: fusing
infrastructure signals lifts within-TLD macro-AUC from 0.569 to 0.701, but
age-matching shrinks that gain to $+0.088$ and removing the age feature leaves about
$+0.041$ (carried by the certificate profile), and because benign domains are sampled
to be old and popular, even this residual is partly a construction artifact. A live
deployment nonetheless surfaces coordinated abuse infrastructure not listed by public
feeds at scoring time, though lead time over blocklists is not yet measured. Beyond
the detector itself, the graduated corpora, gauges, and audit protocol form a reusable
recipe for building phishing benchmarks whose numbers mean what they appear to mean.

\section*{Code and Data Availability}
The confound-control protocol, graduated-corpus build scripts, per-file SHA-256
manifests, and evaluation code \emph{will be released} on publication, together with
the derived corpora of (registrable, label, features). Raw phishing-feed rows are not
redistributed, per the OpenPhish and URLhaus licence terms; the manifests record feed
snapshot dates, counts, and hashes so the corpora can be regenerated from the original
feeds.

\section*{Acknowledgments}
We thank Eshwar R A for a review of an earlier draft.


\end{document}